\documentclass[9pt,twoside,web]{ieeecolor2}
\usepackage{generic}
\usepackage{cite}
\usepackage{amsmath,amssymb,amsfonts}
\usepackage{graphicx}
\usepackage{textcomp}
\usepackage[T1]{fontenc}
\usepackage[caption=false]{subfig}
\usepackage{array}
\makeatletter
\def\ps@titlepagestyle{\ps@headings\def\@oddhead{\hbox{}\scriptsize\textsf{AUTHOR PREPRINT}\hfil\textsf{\thepage}}}
\makeatother
\begin{document}
\title{Timed Electromechanical Corroboration During Exercise and Motion}
\author{Anthony Raffaele, \IEEEmembership{Student Member, IEEE}, Zixuan Fu, \IEEEmembership{Student Member, IEEE}, and Unnikrishna Pillai, \IEEEmembership{Life Fellow, IEEE}
\thanks{This work received no external funding.}
\thanks{The authors are with the Department of Electrical and Computer Engineering, Tandon School of
Engineering, New York University, Brooklyn, NY 11201 USA (e-mail: ar6568@nyu.edu; zf2375@nyu.edu;
up240@nyu.edu).}}

\maketitle

\begin{abstract}
\textit{Objective:} Reduce false alarms of a wearable electrocardiogram monitor by multi-sensor
corroboration, and determine why it weakens at high heart rates and during motion.
\textit{Methods:} Beat retention and artifact admission are derived from the window, the heart
rate and the scatter of the delay. Fixed, sliding and narrowing windows, a
valve-closing feature, weighted fusion of four sensors and motion-based abstention are evaluated on
six public datasets, with rule parameters estimated without the scored subject.
\textit{Results:} Admission of mechanical pulses follows the chance-overlap law, which grows
with the window width and the heart rate, and sliding the window changes electrical admission little. A window that narrows with the heart rate lowers
admission after exercise for both chest sensors and transfers without refitting to a second
exercise cohort. A weighted valve-closing feature and weighted fusion lower it further on one
cohort, while fusion brings no clear gain during exercise on another. During walking, stairs and
cycling admission approaches that of a time-shifted control, and a motion index marks most of that
time for abstention but misses driving.
\textit{Conclusion:} Narrowing and weighting reduce the heart-rate limit, and sliding does not. \textit{Significance:} Chance overlap separates the settings where added sensors help
from those where the monitor should abstain.
\end{abstract}


\section{Introduction}

\IEEEPARstart{A}{n} alarm from a wearable monitor is useful only when it can be trusted, and a
monitor that reads the electrocardiogram alone cannot tell a motion transient from a beat. One way
to restore trust is corroboration. A mechanical sensor worn beside the electrodes records the
contraction that follows each electrical beat after a short delay, and an electrical event is
admitted only when that mechanical event arrives inside a window learned for the wearer. Prior work
has combined electrocardiography with pulse sensing for ambulatory beat detection~\cite{john2022},
combined orthogonal cardiomechanical channels for real-time monitoring~\cite{dmello2019}, reduced
motion contamination in wearable seismocardiography~\cite{javaid2017,skoric2024}, measured cardiac
time intervals from a synchronized electrocardiogram and chest vibration during walking and
cycling~\cite{bhattacharya2025}, and down-weighted corrupted beat intervals by a quality gate
evaluated on public recordings~\cite{demirel2026}. On three public cohorts the timed gate above
rejects most transients injected into the electrocardiogram while keeping nearly every true beat,
the benefit disappears when the mechanical channel is read at the wrong time, and adding sensors
helps only through the part of each sensor's response that the others cannot
predict~\cite{fu2026}. That work also stated its two limits. The gate was weaker during exercise
than at rest, and natural body motion, which corrupts both channels at once, was never tested.

This paper has three goals. The first is to explain why the gate weakens at high heart rate.
The interval from the R peak to the mechanical event is not fixed. The pre-ejection period and the
ejection time both shorten as the heart rate rises, a relation measured by Weissler and
colleagues~\cite{weissler1968} on systolic time intervals, so a window learned at rest sits late
once the heart rate climbs, and the obvious remedy is a window that slides with the heart rate.
The reading is right and the remedy is wrong. The lag does shorten, at a rate
whose pooled value for a sensor carries from one half of the cohort to the other, but the shift is
small next to the beat-to-beat scatter of the lag, and a window that slides admits as many
artifacts as one that stays. What grows with heart rate is the chance that an artifact window
overlaps a mechanical event at all, and its leading term is set by the effective window width times
the heart rate, whatever the delay does. The paper derives that law and tests it on injected transients.

\begin{figure}[!t]\centering
\subfloat[]{\includegraphics[width=0.51\columnwidth]{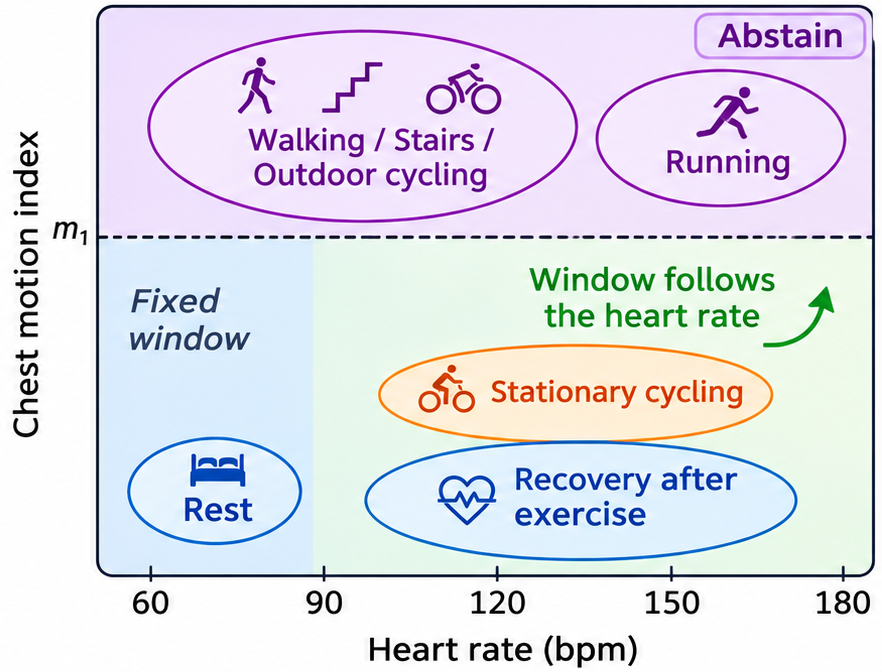}}\hfill
\subfloat[]{\includegraphics[width=0.48\columnwidth]{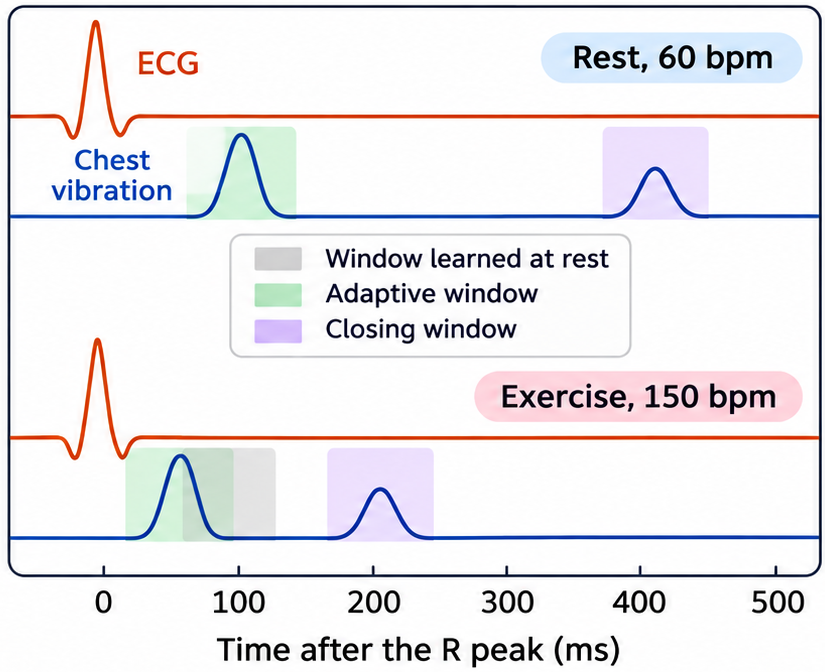}}
\caption{Where and how the timed gate confirms a beat, drawn as a schematic. (a)~Chest motion index against heart rate, with the regions placed by hand and not by measurement. At
rest the window learned in the first forty seconds suffices. After exercise and during stationary
cycling the heart rate is high but the chest is still enough to read, and the window is set by the
heart rate. Above the motion threshold $m_1$, during walking, stair climbing, outdoor cycling and
running, the step swamps the chest vibration and the detector abstains. (b)~One beat at rest and one
during exercise. The chest vibration at valve opening arrives sooner after the R peak when the heart
rate is high, so the window learned at rest sits late, and the window set by the heart rate moves earlier
onto it. A second window at the predicted valve closing adds a weighted check.}
\label{fig:overview}
\end{figure}

The second goal is to lower false alarms where the chest is still enough to read, by the window,
by a second mechanical event and by more sensors, all fitted without the scored subject. A window that narrows as the beat interval shortens lowers admission after exercise
for both chest sensors, and the rule carries over unchanged to a second exercise cohort. The
vibration at valve closing, placed by the Weissler law from the same heart rate, lowers admission
further when it enters as a weighted second feature, and raises it when it enters as a second
condition. The weighted fusion and its deflection criterion are those of~\cite{fu2026}, carried
here to other sensors and to the state after exercise. When two pulse sensors are read together
with the chest sensors on a cohort of thirty-two adults, the weighted combination chosen by that
criterion lowers admission below that of the best single sensor in both states, and the criterion
strongly ranks the fifteen sensor sets. A second cohort of thirty-four adults, with the chest
vibration, the heart sound and pulses at the earlobe and the finger, shows no clear gain from
fusion during short bouts of exercise, when the chest moves, and only a small one in the recovery
that follows them.

The third goal is to mark where corroboration should stop; for body motion the paper gives a limit,
not a cure. Under walking, stairs and cycling in a cohort of fifteen adults admission
approaches the shifted control, and a motion index from the same accelerometer makes the detector
abstain over most of that time. Fig.~\ref{fig:overview} places these settings.
Section~\ref{sec:method} derives the law and states the rules, Section~\ref{sec:data} the data
and the protocol, Section~\ref{sec:results} the results, and Section~\ref{sec:disc} the limits.

\section{The Gate, Its Timing Law and the Rules}\label{sec:method}

\textit{The gate.} The electrocardiogram passes through a Pan--Tompkins-style detector~\cite{pan1985}, and
every detection at time $t_c$ is a candidate. The mechanical channel is band-passed, rectified and
averaged over 20~ms to give a feature $y(t)$, with the seismocardiogram passed at 5 to 40~Hz and
the heart sound at 20 to 150~Hz. For a pulse sensor the feature is the absolute first derivative
of the 0.5 to 10~Hz band, averaged over the same 20~ms, so that its peak sits on the systolic
upstroke. In the first forty seconds, or on other resting
records of the same wearer, the detector learns the delay $\tau_0$ from the R peak to the feature peak
and the reference amplitude $a_0$ of that peak. A candidate is admitted when
\begin{equation}
\max_{|t-t_c-\tau|\le w} y(t)\;\ge\;k\,a_0,\qquad \tau=\tau_0,
\label{eq:gate}
\end{equation}
with half-width $w$ equal to the resting value $w_0=40$~ms. The threshold $k$ sets the operating
point. Conditional retention is the fraction of detected true-beat candidates admitted, and
conditional admission is the fraction of detected injected-transient candidates admitted. For
brevity these are called retention and admission below. Every admission in this paper is read at
the $k$ that keeps 95\% conditional retention.

\textit{The timing law.} Let the lag $\lambda$ from an R peak to the feature peak of the same beat be
Gaussian with mean $\tau_0+s(h-h_0)$ at heart rate $h$, where $h_0$ is the calibration rate and $s$ is
the slope in milliseconds per beat per minute, and let its standard deviation be $\sigma$. The
linear mean is the Weissler relation for the systolic intervals, and the Gaussian scatter is the
beat-to-beat variation of those intervals together with the jitter of the peak picker. The
feature exceeds $k a_0$ over an interval of half-length $r(k)$ about its peak, which is set by the
shape of the averaged feature and shrinks as $k$ rises toward one. The window of~(\ref{eq:gate})
therefore finds the event whenever the peak lies within $w+r(k)$ of the window center, so the
half-width and the threshold enter the timing through $W=w+r(k)$, measured below in milliseconds. Given that its feature crosses the threshold, a true beat
is retained when $|\lambda-\tau|\le W$, and with $\delta=\tau_0+s(h-h_0)-\tau$ the offset of the mean lag from
the window center, the retention is the Gaussian probability of that interval. For a transient that arrives
independently of cardiac phase, as in the mechanical injection below, the window center is uniform over the
beat period $T=60000/h$ ms. Let $q_i(k)$ be the probability that mechanical event $i$ exceeds the
threshold. When the $n_v$ effective event neighborhoods do not overlap, their expected covered
fraction is $(2W/T)\sum_iq_i(k)$, capped at one. More generally, let $C$ denote the fraction of
the period covered by their union. If $P_0$ is the probability of a threshold crossing outside
those neighborhoods, the retention $P_D$ and admission $P_F$ are
\begin{equation}
\begin{split}
P_D&=\Phi\!\Bigl(\frac{W-\delta}{\sigma}\Bigr)-
      \Phi\!\Bigl(\frac{-W-\delta}{\sigma}\Bigr),\\
P_F&=C+(1-C)P_0,\qquad
C\simeq\min\!\left\{1,\frac{2W}{T}\sum_{i=1}^{n_v}q_i(k)\right\},
\end{split}
\label{eq:law}
\end{equation}
where $\Phi$ is the standard normal distribution function, $P_D$ is the retention of a beat whose
feature crosses the threshold under the Gaussian lag model, and the neighborhood of an event is
the stretch of the beat over which a window centered there finds it above threshold. The uniform
phase is the natural model for an artifact. When the arrival is confined to a part of the beat, say
to the phases $\theta_1T$ to $\theta_2T$ after the R peak, the covered fraction is the overlap of
each event's neighborhood with that eligible stretch, divided by the length of the stretch. Writing
$\lambda_i$ for the lag of event $i$ and $W_i=w+r_i(k)$ for its half-width, with $r_i(k)$ the
half-length over which event $i$ stays above threshold, the covered fraction becomes
\begin{equation}
C=\frac{1}{(\theta_2-\theta_1)T}\sum_{i=1}^{n_v}q_i(k)\,
\bigl|[\lambda_i-W_i,\lambda_i+W_i]\cap[\theta_1T,\theta_2T]\bigr|,
\label{eq:lawphase}
\end{equation}
where the bars denote the length of the interval, the neighborhood of an event of the next beat
enters shifted by $T$, the sum requires the neighborhoods not to overlap, with the length of their
union taking its place otherwise, and $\theta_1=0$, $\theta_2=1$ returns the uniform law.
Equation~(\ref{eq:lawphase}) describes an arrival whose own feature can land anywhere in the
eligible stretch, which is the mechanical injection below, where the pulse moves and the window
stays fixed on a true beat. An electrical transient reverses that geometry. It is judged by a window
set $\tau$ after it, so when its arrival is confined to the middle of the beat the window centers
run from $\theta_1T+\tau$ to $\theta_2T+\tau$, past the opening event at every rate in these data,
and what such a window can meet is the valve-closing vibration and whatever other energy exceeds
the threshold, through the later terms of~(\ref{eq:law}). The mechanical tests below therefore
check the geometry of the law, and the electrical results rest on measured admission. The two
halves of~(\ref{eq:law}) pull in different directions. Under uniform phase the delay $\tau$ enters
only the retention, through $\delta$, and once the window is wide next to $\sigma$ a shift of the
lag by a fraction of $W$ costs little retention, because the Gaussian mass lost at one edge of the
window is nearly regained at the other. Under a restricted phase a moved window changes the overlap
as well. The leading chance-overlap term grows with $h$ whatever $\tau$ does, and with a nonzero
floor $P_0$ the admission grows less than in proportion to it. At a fixed operating point the
detector controls it primarily through $W$. For a resting window of 40~ms and a feature that stays above threshold for a further
20~ms on either side of its peak, the covered share of the period doubles between a resting rate and
a rate after exercise, and the leading term of admission doubles with it. The law also says what a
second mechanical event per beat can do. A second window on the valve-closing vibration sits a fixed
time after the first, so a transient whose first window falls on the opening event of a beat finds
the closing event of the same beat in its second window, and a rule that requires both events
removes little of the chance overlap. Every true beat whose closing peak falls outside its window is
lost under such a rule, and the threshold must then fall to hold retention. The closing event
therefore pays its way only when the detector weighs its amplitude rather than requiring its
presence, which is the form adopted below.

\textit{Three rules.} The sliding rule sets $\tau=\tau_0+s(h-h_0)$, held at or above $w$ so that
the window never reaches back past the R peak, with $h$ the heart rate from the median of the last
eight intervals between confirmed beats, so that an artifact cannot move the window that judges it.
The narrowing rule keeps the leading factor $2W/T$ approximately constant by setting
\begin{equation}
w(h)=\min\bigl(w_0,\;\max(w_0\,(h_0/h)^{\gamma},\;w_1)\bigr),
\label{eq:narrow}
\end{equation}
with the floor $w_1=10$~ms, and the exponent $\gamma$ chosen on held-out subjects from a fixed grid. The
exponent one holds the leading covered-share approximation constant when $r(k)$ is small next to $w$;
a larger exponent narrows faster, which the fit on held-out subjects prefers because $r(k)$ does
not shrink with the window and the scatter $\sigma$ does not shrink with the heart rate. The floor
$w_1$ keeps the window wider than the jitter of the peak picker. For the chest vibration the
delay also slides, because the vibration feature is attributed to aortic valve opening, which follows the pre-ejection
period. For the heart sound the delay stays at $\tau_0$, because its measured slope is shallower and
sliding did not improve held-out admission. The heart rate that drives both rules comes from previously confirmed
beats, which limits how far a run of transients can pull the window toward itself. In the two-feature analysis it comes from every electrocardiogram event. The closing rule reads a second
feature peak in a window of the same width centered at $\tau+T_v(h)$, with the ejection time
\begin{equation}
T_v(h)=c_0-c_1 h
\label{eq:lvet}
\end{equation}
from Weissler and colleagues~\cite{weissler1968}, with $c_0=413$~ms and $c_1=1.7$~ms per beat per minute for men and
$418$ and $1.6$ for women, each subject's sex taken from the demographic record (male constants on EPHNOGRAM, which records no sex), and learns a reference amplitude $a_2$ for that peak at calibration. The ratio of the closing peak to
$a_2$ is a second feature, and it is combined with the opening ratio by the weights of the next
paragraph rather than imposed as a second condition. The closing check waits for the ejection time
before it can decide, which adds to the latency of the detector by the length of $T_v(h)$.

\textit{Several sensors.} With $n$ sensors each candidate gives a vector $\underline{x}$ whose
entries are the logarithms of the ratios of the window peak to $a_0$, one per sensor, with each
ratio floored at one hundredth. The logarithm tames the long upper tail of the ratio after exercise,
when the mechanical amplitude can rise to several times its resting value. The detector admits
when $\underline{\mu}^{*}G^{-1}\underline{x}$ exceeds a threshold, where $\underline{\mu}$ is the
mean difference of $\underline{x}$ between detected true-beat and transient candidates and $G$ is
the $n\times n$ average of their two covariance matrices, both estimated on
other subjects. The
deflection $d^2=\underline{\mu}^{*}G^{-1}\underline{\mu}$ scores a sensor set before any threshold
is chosen~\cite{rao1973,fu2026}, and under the equal-covariance Gaussian approximation the predicted
admission at 95\% conditional retention is
$1-\Phi(d-1.645)$, since the weighted score of a true beat sits $d$ standard deviations above that
of a transient. The asterisk denotes the transpose. A sensor whose ratio is predictable from the
others adds little to $d^2$.
The same weighting serves the closing check, with the opening and closing ratios of one sensor as
the two entries of $\underline{x}$.

\textit{Abstention.} A motion index $m$ is the root mean square of the accelerometer magnitude in
the 0.5 to 5~Hz band over 2~s, which is the band of the step and the pedal stroke and lies below the
band of the seismocardiogram. The detector abstains, and reports no decision, while $m>m_1$, where
$m_1$ is the 99th percentile of $m$ while sitting, pooled over the other subjects. Abstention is the
right output when the mechanical channel cannot corroborate, because a gate that still answers then
admits at the rate of the shifted control and the confirmation means nothing.

\section{Data and Protocol}\label{sec:data}

Six public resources are used, all de-identified and collected under the ethics approvals of the
original studies; the authors had no contact with any participant. SensSmartTech~\cite{sst}, from
PhysioNet~\cite{physionet}, gives 338 recordings of 30~s from 32 adults, 96 at rest and 242 after exercise, with the electrocardiogram, the heart sound, a chest
accelerometer, and photoplethysmograms at two wavelengths at the carotid and brachial sites. EPHNOGRAM~\cite{ephnogram,kazemnejad2024} gives the 23
exercise records of 12 subjects used in~\cite{fu2026}, with the electrocardiogram and the heart
sound, and CEBS~\cite{cebs} gives the 20 resting records of~\cite{fu2026} with the seismocardiogram.
PPG-DaLiA~\cite{reiss2019} gives about two and a half hours from each of 15 adults during eight daily
activities, with a chest unit that records the electrocardiogram and a three-axis accelerometer at
700~Hz; the axis with the most energy in the 5 to 40~Hz band while sitting serves as the
seismocardiogram. The pulse transit time set of Mehrgardt and colleagues~\cite{ptt} gives 22 adults
sitting, walking and running with a finger photoplethysmogram and a finger inertial unit, and is used
only to test the gyroscope as a cardiac sensor. Auricle~\cite{auricle} gives about half an hour from
each of 42 adults in its non-clinical cohort with the electrocardiogram, a chest accelerometer, a digital stethoscope,
and photoplethysmograms at the earlobe and the finger, with labelled periods of rest and two short
bouts of light exercise. The first session of the 34 subjects whose records carry these labels and
read without error is used, and the rest within ninety seconds after a bout is scored as recovery.
All channels are resampled to 500~Hz, or 1000~Hz for
the heart sound, and Auricle is read at its own 1000~Hz.

\textit{Injection and scoring.} The artifact challenge is that of~\cite{fu2026}. Transients shaped
as biphasic derivative-of-Gaussian pulses, 80~ms long and three quarters of the median R amplitude,
are injected into the electrocardiogram only, in a random fifth of the RR gaps, with each center at
least three tenths of the gap from either beat. This margin, tighter than the 250~ms of~\cite{fu2026},
places transients at high heart rates too. Clean-record detections provide the beat times used to
label candidates, but retention is conditional on a beat candidate remaining after detection of
the corrupted electrocardiogram. At high heart rate the detector refractory period can suppress
the beat following a transient; that end-to-end loss is therefore outside the reported retention.
On SensSmartTech a resting record is calibrated on the other resting
records of the same wearer, since each record lasts 30~s. A control reads every sensor 3.7~s late,
circularly within the record, on SensSmartTech and 20~s late elsewhere, with the same windows and
the same heart rate, so that it differs from the gate only in the delay, and is read at the $k$ of
its gate; on PPG-DaLiA the control is read at its own 95\% retention point. For the timing-law test the
same 80~ms pulse is added to the mechanical channel instead, once at times uniform over the RR
gap and once with the margin of the electrical injection, and a pulse counts as admitted when its
feature reaches $k a_0$ inside the window of a true beat, so that both forms of the law are tested.

\textit{Held-out fitting.} The slope $s$ and the exponent $\gamma$ are learned on one half of the
SensSmartTech subjects and applied to the other half, and the halves are then swapped; the rule
learned on all SensSmartTech subjects is applied unchanged to EPHNOGRAM and CEBS. The weights
$\underline{\mu}$ and $G$ are estimated for each subject from the other subjects. The abstention
level $m_1$ is pooled over the other subjects. Slopes, exponents, fusion weights and abstention
levels are estimated without the scored subject. Admission is summarized at the empirical 95\%
conditional-retention point of the pooled held-out scores, set separately for each state, so each result is a point on the
empirical operating curve rather than a threshold fixed in advance. Intervals come from resampling subjects. Differences between rules are
paired, since every rule scores the same events in the same resamples.

\section{Results}\label{sec:results}

\begin{figure*}[!t]\centering
\subfloat[]{\includegraphics[width=0.32\textwidth]{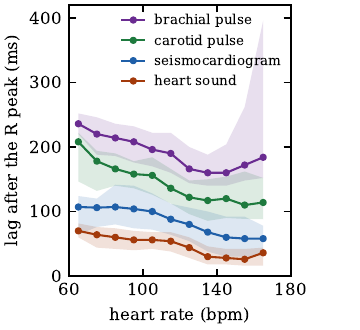}}\hfil
\subfloat[]{\includegraphics[width=0.32\textwidth]{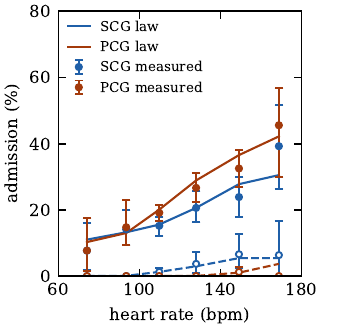}}\hfil
\subfloat[]{\includegraphics[width=0.32\textwidth]{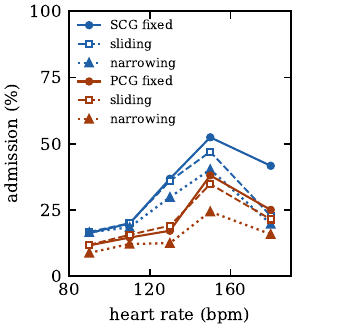}}
\caption{The lag, the chance overlap and the window rules on SensSmartTech. (a)~Median lag from the
R peak to the feature peak against heart rate for the four sensors, pooled over 32 subjects, with
the interquartile band. The slopes, each the median over subjects of a least-squares fit within
the subject, are $-0.85$~ms per beat per minute for the seismocardiogram, $-0.55$ for the heart
sound, $-0.48$ for the carotid pulse and $-0.75$ for the brachial pulse. (b)~Admission of pulses
added to the mechanical channel after exercise, in heart-rate bands holding at least fifty pulses,
with 95\% subject-bootstrap intervals, against the law evaluated per pulse from the record delay,
the pulse's own threshold crossing and the adjacent-beat copy of the window, without the floor
$P_0$. Filled markers are measured admission and solid lines the law~(\ref{eq:law}) for pulses
placed uniformly over the beat interval; open markers and dashed lines are the same for pulses
kept to the middle two fifths of the interval, with the law~(\ref{eq:lawphase}).
(c)~Admission of electrical transients by heart-rate band after exercise, for the fixed window,
the sliding window and the narrowing window, each read at the threshold that gives 95\%
conditional retention pooled over all bands; the retention within a band is counted against every
reference beat.}
\label{fig:law}
\end{figure*}

\textit{The lag follows the heart rate.} Fig.~\ref{fig:law}(a) shows the lag from the R peak to
each sensor's feature peak against heart rate. Every lag shortens as the heart speeds up, and the
slope is steepest for the seismocardiogram, here read as aortic valve opening, and shallower for
the heart sound, read as valve closure, and for the carotid pulse; these readings are
interpretations, since valve timings were not referenced independently. The slope of
the brachial pulse exceeds that of the carotid pulse, as the longer arterial path shortens too. One slope per sensor learned on half the subjects serves the other half, and the two halves
agree to within about a third for the seismocardiogram and a seventh for the heart sound. The interquartile bands are wide, however. For the
seismocardiogram the band is about as wide as the whole shift between rest and the highest rates,
and that width is what the sliding rule meets. The heart rate that drives the rules, taken from
confirmed beats, is more than a tenth off the rate of the surrounding clean beats on fewer than one
beat in twenty, so the rules are not limited by their input.

\textit{The chance overlap.} Fig.~\ref{fig:law}(b) tests the admission term of~(\ref{eq:law})
and its restricted form~(\ref{eq:lawphase}). Pulses added to the mechanical channel at times
unrelated to the beat are admitted at a rate that rises with heart rate for both sensors, and the
law, evaluated with the pulse's own threshold crossing and the share of pulses that reach threshold,
follows the measured trend across the bands, with the largest gap in the highest band of the
seismocardiogram, which holds few pulses. The beat period shrinks while the window does not. Pulses
kept to the middle of the beat are admitted at most a few percent of the time, because the window
of the beat reaches that stretch only when the beat is short enough. For the seismocardiogram the
restricted law~(\ref{eq:lawphase}) follows the measured rate to within about a point in every
band, with admission already present below the highest rates. For the heart sound the law and
the measurement both stay near zero up to the next-to-highest band, and in the highest band the
law predicts a rise of a few percent where none of the pulses in that band was admitted, a band
too small to settle whether the risk there is zero.

\begin{table}[!t]
\caption{Admission (\%) of Electrical Transients at the Threshold Giving 95\% Conditional Retention Pooled Over Held-Out Subjects. The lower block uses the narrowing window on the events of the two-feature analysis, and is compared within itself.}
\label{tab:rules}
\centering
\footnotesize
\setlength{\tabcolsep}{4pt}
\begin{tabular}{@{}llccc@{}}
\hline
Data, sensor & State & Fixed & Sliding & Narrowing \\
\hline
SensSmartTech, SCG & rest & 2.1 & 2.1 & 2.1 \\
SensSmartTech, SCG & after exercise & 26.3 & 25.1 & 22.3 \\
SensSmartTech, PCG & rest & 9.9 & 9.8 & 9.4 \\
SensSmartTech, PCG & after exercise & 17.1 & 17.6 & 13.0 \\
EPHNOGRAM, PCG & exercise & 26.4 & 30.0 & 21.7 \\
CEBS, SCG & rest & 5.4 & 5.5 & 5.2 \\
\hline
 & & \multicolumn{3}{c}{Weighted score} \\
Data, sensor & State & Opening & \multicolumn{2}{c}{Opening and closing} \\
\hline
SensSmartTech, SCG & rest & 4.2 & \multicolumn{2}{c}{3.9} \\
SensSmartTech, SCG & after exercise & 29.0 & \multicolumn{2}{c}{18.4} \\
SensSmartTech, PCG & rest & 9.2 & \multicolumn{2}{c}{3.0} \\
SensSmartTech, PCG & after exercise & 15.3 & \multicolumn{2}{c}{9.4} \\
EPHNOGRAM, PCG & exercise & 26.0 & \multicolumn{2}{c}{21.9} \\
\hline
\end{tabular}
\end{table}

\textit{Sliding against narrowing.} Table~\ref{tab:rules} gives the admission of electrical
transients under the three window rules, and Fig.~\ref{fig:law}(c) resolves it by heart-rate band
after exercise. On SensSmartTech and CEBS the sliding window changes admission by about one point,
and every paired interval there includes zero. On EPHNOGRAM, where the learned heart-sound delays
are short and the slide runs into the floor $\tau\ge w$, it raises admission. The narrowing window lowers admission after
exercise by about four points for both chest sensors on SensSmartTech, with paired intervals clear
of zero, and the same rule applied unchanged to EPHNOGRAM lowers it by the same amount, with
eighteen of its twenty-three records improved. At rest and on CEBS, where the scored rate stays
near the calibration rate, the rule leaves the window nearly as it is and admission changes by less than a point. The
gain concentrates in the highest bands of Fig.~\ref{fig:law}(c), where the fixed window admits up
to half the transients and the narrowed one admits about a quarter to a half fewer. Retention in
those bands is several points below 95\% for every rule, because the operating point is set once for
all bands after exercise and the band retention counts every reference beat, including those the
electrocardiogram detector lost after a transient. There the narrowed window
keeps one to three points less retention than the fixed one, which is the cost the law predicts
once the window approaches the scatter of the lag. The exponent chosen on either half of the
subjects is three for the heart sound, the largest value of the grid, and two or one and a half for the seismocardiogram, whose
admission differs little between those two values.

\textit{The valve-closing peak.} The lower block of Table~\ref{tab:rules} gives the weighted score
formed from the opening ratio alone and from the opening and closing ratios together, with weights
held out by subject. The closing peak lowers admission after exercise by over a third for both
chest sensors, and at rest it lowers the heart-sound
admission by two thirds. On EPHNOGRAM the gain is smaller but keeps its sign. The closing peak sits
30 to 80~ms earlier than $\tau_0+T_v(h)$ predicts, because $\tau_0$ is the feature lag and not the pre-ejection period, so a window of the resting width placed by the law
misses many real closings. Imposed as a second condition at the same threshold, the closing check
therefore raises admission in every cell but one, because the threshold has to fall to hold
retention. As a weighted feature it carries its
information without that cost. The check waits for the ejection time, which adds about 0.16  to 0.32~s to the latency of each decision, longer at rest than after exercise.

\begin{figure}[!t]\centering
\subfloat[]{\includegraphics[width=0.49\columnwidth]{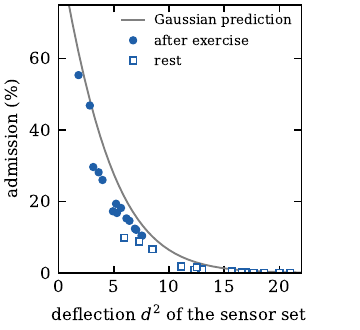}}\hfil
\subfloat[]{\includegraphics[width=0.49\columnwidth]{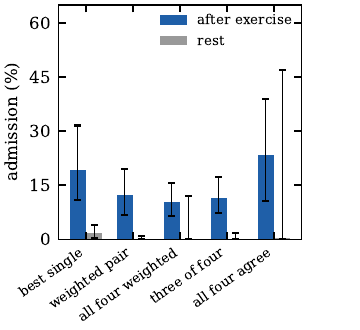}}
\caption{Four sensors on SensSmartTech with weights held out by subject. (a)~Admission at 95\%
conditional retention against the deflection of each of the fifteen sensor sets, at rest and after exercise,
with the Gaussian prediction. The rank correlation between deflection and admission is $-0.96$ at
rest and $-0.98$ after exercise. (b)~Admission for the best single sensor, the weighted pair the
criterion selects, all four weighted, the three-of-four vote and the rule that all four must agree,
with 95\% subject-bootstrap intervals. The best single sensor is the seismocardiogram at rest and the
heart sound after exercise.}
\label{fig:fusion}
\end{figure}

\textit{Several sensors.} Fig.~\ref{fig:fusion}(a) plots admission against the deflection of each
sensor set. The points fall on one descending curve in both states, the Gaussian prediction lies above the
measured points at small deflection and meets them as the deflection grows, and the criterion strongly ranks the fifteen sets. The ranking is descriptive, since the deflection of each set is computed on the same held-out folds that score it. Fig.~\ref{fig:fusion}(b) compares the rules. At rest the weighted pair the
criterion selects and the weighted four both admit none of the transients detected at rest, from a
best single
sensor near two percent. After exercise the weighted four admit about half as many transients as the
best single sensor with these features, the three-of-four vote comes close, and the rule that all four must agree is worse than the best single
sensor, because the two pulse sensors are poor after exercise and a conjunction cannot weight them
down. The weighted pair falls between the single sensor and the four, so each added chest or pulse
sensor still pays after exercise, where at rest the pair already reaches zero. The second carotid
wavelength adds almost nothing to the deflection of the first. On the finger set of~\cite{ptt} the gyroscope admits as many transients as the shifted control
in every activity and adds nothing to the finger pulse, so a gyroscope at that site is not a cardiac
sensor.

\begin{figure}[!t]\centering
\includegraphics[width=0.84\columnwidth]{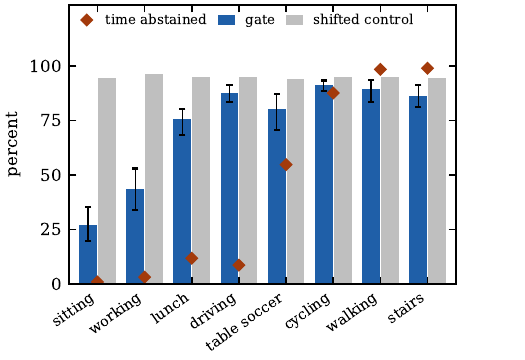}
\caption{Daily activities on PPG-DaLiA with the chest accelerometer as the mechanical channel.
Admission of injected transients at 95\% conditional retention for the gate, with 95\%
subject-bootstrap intervals, and for the shifted control, shown without intervals, and the share of
recording time the motion index marks for abstention, by activity.}
\label{fig:motion}
\end{figure}

\textit{Motion.} Fig.~\ref{fig:motion} gives the gate on daily activities. Sitting and desk work
keep the gate well below the control. From lunch onward the gate rises toward the control, and
during walking, stairs and cycling it approaches the control without reaching it. The step and the pedal stroke put energy into the
chest channel at every candidate, and the envelope feature of this gate cannot separate them from the beat. The motion
index marks most of the recording time in those activities for abstention, which is a share of time
and not a share of the false admissions removed, so the detector reports no decision rather than
a false confirmation over that time. Driving is the exception. Car vibration swamps the gate as well, and the index,
set on sitting, does not catch it. Lunch and table soccer sit between the desk and the
road, with the gate well above its resting value and the index marking only part of the time, so the
rule abstains too little there. The shifted control stays near the conditional-retention level in
every activity, which is the mark of a channel that corroborates nothing.

\textit{A second cohort.} Auricle repeats the sensor comparison during and after short bouts of
exercise with four different sensors, the chest vibration, the heart sound, and pulses at the earlobe
and at the finger. Its single sensors are weaker than those of SensSmartTech, and the finger pulse is
the best of them. During the bouts the chest moves, the chest vibration carries no deflection, and no
combination clearly improves on the finger pulse, which is the motion limit of Fig.~\ref{fig:motion} seen
in a second cohort. In the recovery after each bout the chest is still again, but the heart rate
stays only modestly above rest. Adding the chest sensors to the finger pulse then lowers admission
only slightly, with paired intervals that reach zero for most sets, and weighting all four does no
better than the finger pulse alone, because the earlobe pulse adds little deflection and its weights,
estimated on the other subjects, add noise. This cohort therefore does not test the gain at the heart
rates of Fig.~\ref{fig:fusion}.

\section{Discussion and Limitations}\label{sec:disc}

The law~(\ref{eq:law}) explains both the failure and the remedies. The lag does shorten with heart
rate, and the pooled slope of a sensor transfers between halves of the cohort, but the shift between the calibration rate
and the common rates after exercise is a fraction of the per-beat scatter, so sliding the window buys
almost no retention and no admission at all. At a fixed threshold, the chance overlap grows with
the heart rate and the window, so narrowing is the direct control. Narrowing it costs retention, since the
scatter does not shrink with heart rate, and the exponent chosen on held-out subjects is where that
cost balances the gain. After exercise is still well above rest for every rule, so the heart-rate
limit is reduced and not removed. The closing peak carries real information and the Weissler law
places it close to the measured closing peak, but the offset between the feature lag and the
pre-ejection period, and the added latency of an ejection time, remain. The valve-closing check is
therefore a feature for the weighted score and not a gate of its own.

The shifted control falls with the narrowing rule as well, so part of its gain is a stricter gate
in general, and the rule should be read as a change of the operating curve and not only of the
timing. The controls on SensSmartTech, EPHNOGRAM, CEBS and the finger set read the shifted sensor
at the threshold of the gate, while the control of Fig.~\ref{fig:motion} and of~\cite{fu2026}
resets the threshold on the shifted feature, so a control is compared only with the gate beside it. Retention is conditional on detected beat candidates,
because the tighter injection margin lets a
transient swallow the following beat at high rates. The
highest band after exercise holds few transients, and the per-band operating point is pooled. The
DaLiA chest sensor is a belt accelerometer and not a patch, and its admission while sitting is far
above the SensSmartTech resting value, so the mounting of the sensor matters. A single chest unit was used throughout, and a wearable four-sensor realization is future work. Sensors on separate patches would have to share a clock to within a few milliseconds, a small
part of the window half-width, and whether a human body communication link~\cite{maity2019,ixana}
holds separate patches to that margin is untested. A missing mechanical match is also not proof that a candidate is an
artifact, since a premature beat or a pulse deficit can be electrically real and mechanically weak, so
an unconfirmed candidate signals uncertainty rather than a rejection. Natural electrical motion artifacts, clinical events and live wear
remain untested. The motion test used
transients injected into the electrocardiogram during motion, not the electrical artifacts that
motion itself produces, and the admission of those is a question for a recording with annotated
artifacts. The fixed time-shift control was chosen to exceed the physiological delays but does not
replace a distribution of randomized shifts. The closing window also keeps a fixed offset because the feature lag is not the pre-ejection
period; calibrating the closing lag at rest may remove it, but was not evaluated here.

\section{Conclusion}

The admission of artifacts after exercise by timed electromechanical corroboration is consistent
with chance overlap with the mechanical events of the beat, at a rate set by the window width and
the heart rate, and not with a drifted window, so sliding the window changes admission little. The false-alarm rate is lowered where the chest is still enough
to read: a window that narrows with the heart rate lowers it and transfers across cohorts, the
valve-closing vibration lowers it further as a weighted feature, and a weighted combination of
chest and pulse sensors chosen by the deflection criterion brings it below that of any single
sensor on SensSmartTech, with no clear gain during exercise on Auricle. Where the chest moves,
under walking, stairs and cycling, the envelope feature of the chest vibration approaches its
shifted control, and the honest output is no decision, which a motion index from the same
accelerometer provides for most of that time but not during driving. The corroborators are commodity
sensors, and the gate, the weighted score and the motion index run on a phone, which is why six
public cohorts could test them. Both limits that remain, the fixed offset of the closing window and
the loss of the chest channel under motion, come from inferring valve timing from vibration. The
gate, the law and the deflection criterion apply to any corroborator, and a wearable ultrasound
patch that images the aortic valve during exercise~\cite{hu2023} would enter the weighted score as
one more sensor, with its increment over the chest and pulse channels read from the same criterion.

\section*{Data Availability}
All recordings are public. SensSmartTech~\cite{sst}, EPHNOGRAM~\cite{ephnogram}, CEBS~\cite{cebs}, the
pulse transit time set~\cite{ptt} and Auricle~\cite{auricle} are on PhysioNet~\cite{physionet}, and PPG-DaLiA~\cite{reiss2019} is in the UCI
Machine Learning Repository.

\section*{Acknowledgment}
AI tools were used mainly for editorial assistance including proofreading, literature search and
language refinement. All theoretical developments, derivations and conclusions are the authors' work.

\end{document}